\documentclass[12pt,a4paper]{article}
\usepackage{latexsym}	
\usepackage{amsmath}
\usepackage{amsthm}
\usepackage{amssymb}
\usepackage{graphicx}

\usepackage{amsmath}
\usepackage{amsthm}
\usepackage{amsmath,amssymb}
\usepackage{graphicx}
\def\ba{\begin{eqnarray}}
\def\ea{\end{eqnarray}}

\def\ba{\begin{eqnarray}}
\def\ea{\end{eqnarray}}

\def\be{\begin{equation}}
\def\ee{\end{equation}}

\theoremstyle{plain}

\begin{document}

\title{About shock-waves and the semi-classical high energy limit of higher derivative gravities}

\author{Osvaldo P. Santill\'an
\thanks{Electronic addresses: firenzecita@hotmail.com \\
\textit{\small{$^1$Instituto de Matem\'atica Luis Santaló (IMAS) CONICET,}}\\
\textit{\small{Ciudad Universitaria, 1428 Buenos Aires, Argentina.}}\\
\textit{\small{$^2$Bogoliubov Laboratory of Theoretical Physics, JINR, Dubna, 141980, Russia}}}}
\date{}

\maketitle

\begin{abstract}
The eikonal limit for non local theories of gravity is studied, for the scattering of two particles with energies much larger than its mass.  For a large class of models \cite{modesto1}-\cite{modesto4}, its is shown that, regardless the order of derivatives of the equations of motion, the limit is described by a topological theory which is a generalization of the one \cite{verlinde}. The shock wave interpretation of the $S$ matrix is elucidated by finding solutions of the equations of motion of the model, in the shock limit.
\end{abstract}

\section{Introduction}
The study of classical or semi-classical  limits of renormalizable theories of gravity, beyond GR, is of key interest. An special role is played by the eikonal limit, in which the semi classical approximation simplifies the description. The present work deals with the eikonal limit of the gravitational models of \cite{modesto1}-\cite{modesto4}. 
There exist several types of eikonal limits in the literature, some are related to scattering of massless particles  with high center of mass energy, and others study  scattering between a extremely heavy and a extremely light particle. This first situation will be considered here, and the corrections to the Shapiro time delay and angle deflection will be partially estimated. The models under study are described by a generic lagrangian of the form
\begin{equation}\label{tat}
S_g=\frac{1}{16\pi G_N}\int \bigg[R+R F_1(\square) R+R_{\mu\nu}F_2(\square)R^{\mu\nu}+R_{\mu\nu\alpha\beta}F_3(\square)R^{\mu\nu\alpha\beta}\bigg]\sqrt{-g}d^4x +S_{gf}.
\end{equation}
Here $S_{gf}$ is a gauge fixing term,  $\square$ denotes the wave D'Alambert operator on the curved background, and the quantities $F_i(\square)$ are functions of this operator.  In several situations, they will be assumed to be analytical in some neighbourhood of zero. This generic action encodes the renormalizable model of Stelle \cite{stelle1}-\cite{stelle2} or the super-renormalizable models introduced in \cite{modesto1}-\cite{modesto4} as particular cases. 

The task considered here is the scattering of two highly energetic particles by graviton interchange, at large impact parameter $b$ and small deviation angle. The energies of the particles are way bigger than their mass, so at zeroth order they may be considered as massless. This is the essence of the eikonal approximation, in a very rough sense, to be specified further below.

The present work is organized as follows. In section 2, the propagator of the models under consideration is derived. In section 3, the eikonal approximation is specified and the underlying topological field theory is characterized. In section 4 the relation of the model with the shockwave geometries is described. In section 5, the eikonal $S$ matrix for these models is derived, and some concrete applications are outlined. 

\section{The leading quadratic approximation}
The eikonal approximation requires the calculation of the propagator $D_{\mu\nu,\alpha\beta}$ corresponding to a perturbation  $g_{\mu\nu}=\eta_{\mu\nu}+h_{\mu\nu}$ around flat space.  This can be found by retaining the quadratic terms in $h_{\mu\nu}$ in the gravitational action. After some standard calculation, it follows that the quadratic terms for the model given above are collected as \cite{kolvisto}
$$
S^2_g=\frac{1}{32\pi G_N}\int \bigg[\frac{1}{2}h^{\alpha\beta}\eta_{\alpha\mu}\eta_{\beta\nu} \square a(\square) h^{\mu\nu}+h^{\alpha\beta}\eta_{\beta\mu}  b(\square)\partial_\alpha\partial_\nu h^{\mu\nu}+h   c(\square)\partial_\mu\partial_\nu  h^{\mu\nu}
$$
\begin{equation}\label{cuadratizada}
+\frac{1}{2}h   \square d(\square)  h+h^{\alpha\beta}   \frac{f(\square)}{\square}\partial_\alpha\partial_\beta\partial_\mu\partial_\nu  h^{\mu\nu}\bigg] d^4x+S_{gf}.
\end{equation}
In the last expressions, the quantities
$$
a(\square)=1-\frac{1}{2} F_2(\square)\square-2F_3(\square)\square+a_{gf},\qquad 
b(\square)=-1+\frac{1}{2} F_2(\square)\square+2F_3(\square)\square+b_{gf},
$$
$$
c(\square)=1+2 F_1(\square)\square+\frac{1}{2}F_2(\square)\square+c_{gf},\qquad
d(\square)=-1-2 F_1(\square)\square-\frac{1}{2}F_2(\square)\square+d_{gf},
$$
$$
f(\square)=-2 F_1(\square)\square-F_2(\square)\square-2F_3(\square)\square+f_{gf},
$$
were introduced, where subscript ``$gf$" indicates gauge fixing terms. The present choice is the De Donder gauge
$$
\partial_\mu h^\mu_\nu=\frac{1}{2}\partial_\nu h^\mu_\mu.
$$
 The  GR limit  corresponds to $F_i(\square)\to 0$. This limit, for the De Donder gauge, after the redefinition $h_{\mu\nu}\to \sqrt{16\pi G_N}h_{\mu\nu}$ should lead to the well known GR linearized gauge fixed action
$$
S_{GR}=\int \bigg[\frac{1}{4}h^{\alpha\beta}\eta_{\alpha\mu}\eta_{\beta\nu} \square h^{\mu\nu}
-\frac{1}{8}h   \square  h\bigg] d^4x.
$$
This leads to the gauge fixed coefficients
$$
a_d(\square)=1-\frac{1}{2} F_2(\square)\square-2F_3(\square)\square,\qquad 
b_d(\square)=\frac{1}{2} F_2(\square)\square+2F_3(\square)\square,
$$
$$
c_d(\square)=2 F_1(\square)\square+\frac{1}{2}F_2(\square)\square,\qquad
d_d(\square)=-\frac{1}{2}-2 F_1(\square)\square-\frac{1}{2}F_2(\square)\square,
$$
\begin{equation}\label{donde}
f_d(\square)=-2 F_1(\square)\square-F_2(\square)\square-2F_3(\square)\square.
\end{equation}
For generic gravity theories, the introduction of
\begin{equation}\label{ripol2}
\omega_{\mu\nu}=\frac{k_\mu k_\nu}{k^2}, \qquad \theta_{\mu\nu}=\eta_{\mu\nu}-\frac{k_\mu k_\nu}{k^2},
\end{equation}
and the Barnes-Rivers operators
$$
P^2_{\alpha \beta,\mu\nu}=\frac{1}{2}(\theta_{\beta \mu}\theta_{\alpha\nu}+\theta_{\beta\nu}\theta_{\alpha\mu})-\frac{1}{3}\theta_{\beta\alpha}\theta_{\mu\nu}
$$
$$
P^1_{\alpha \beta,\mu\nu}=\frac{1}{2}(\theta_{\beta\mu}\omega_{\alpha\nu}+\theta_{\beta\nu}\omega_{\alpha\mu}+\theta_{\alpha\mu}\omega_{\beta\nu}+\theta_{\alpha\nu}\omega_{\beta\mu})
$$
$$
P^{0-s}_{\alpha \beta,\mu\nu}=\frac{1}{3}\theta_{\beta\alpha}\theta_{\mu\nu},\qquad
P^{0-w}_{\alpha \beta,\mu\nu}=\omega_{\beta\alpha}\omega_{\mu\nu},
$$
\begin{equation}\label{ripol}
P^{0-sw}_{\alpha \beta,\mu\nu}=\frac{1}{\sqrt{3}}\theta_{\beta\alpha}\omega_{\mu\nu},\qquad
P^{0-ws}_{\alpha \beta,\mu\nu}=\frac{1}{\sqrt{3}}\omega_{\beta\alpha}\theta_{\mu\nu},
\end{equation}
may be useful and simplify the calculations considerably. 
These formulas may be expressed in the coordinate space by making the change
$$
\omega_{\mu\nu}=\frac{\partial_\mu \partial_\nu}{\square}, \qquad \theta_{\mu\nu}=\eta_{\mu\nu}-\frac{\partial_\mu \partial_\nu}{\square}.
$$
There are several identities satisfied for these operators, which have been worked out in the literature, for instance in \cite{barnes1}. The one of interest for the present purposes  is that,  given an expression of the form
$$
D=a_2 P^2+a_1 P^1+a_s P^{0-s}+a_w P^{0-w}+a_{sw}\sqrt{3}(P^{0-sw}+P^{0-ws}),
$$
its inverse is 
\begin{equation}\label{inverso}
D^{-1}=\frac{1}{a_2} P^2+\frac{1}{a_1} P^1+\frac{1}{a_s a_w-3 a_{sw}^2}\bigg[a_w P^{0-s}+a_s P^{0-w}-a_{sw}\sqrt{3}(P^{0-sw}+P^{0-ws})\bigg].
\end{equation}
The last formula is useful for calculating the desired propagator. In order to exemplify the technique, note for instance that in momentum space, the first term of the action \eqref{cuadratizada} is mapped to
$$
h^{\alpha\beta}\eta_{\alpha\mu}\eta_{\beta\nu} \square a(\square) h^{\mu\nu}\to -k^2a(-k^2)h^{\alpha\beta}\eta_{\alpha\mu}\eta_{\beta\nu}  h^{\mu\nu}.
$$
By taking into account \eqref{ripol2}, it is clear that $\eta_{\mu\nu}=\theta_{\mu\nu}+\omega_{\mu\nu}$, and the last identity is
$$
-k^2a(-k^2)h^{\alpha\beta}\eta_{\alpha\mu}\eta_{\beta\nu}  h^{\mu\nu}=-k^2a(-k^2)h^{\alpha\beta}(\theta_{\alpha\mu}\theta_{\beta\nu}+\theta_{\alpha\mu}\omega_{\beta\nu}+\omega_{\alpha\mu}\theta_{\beta\nu}+\omega_{\alpha\mu}\omega_{\beta\nu})  h^{\mu\nu}
$$
$$
=-k^2a(-k^2)h^{\alpha\beta}(P^{2}_{\alpha\beta, \mu\nu}+P^{0}_{\alpha\beta, \mu\nu}+P^{1}_{\alpha\beta, \mu\nu}+P^{0-w}_{\alpha\beta, \mu\nu})  h^{\mu\nu},
$$
the definition of the Barnes Rivers operators \eqref{ripol} was employed in the last step.  Therefore, this term is written entirely as a linear combination of the Barnes-Rivers operators. The analogous procedure may be applied for the remaining terms of the action as well. After applying it, the result is
$$
S^2_{gf}=\int h^{\alpha\beta} D^{-1}_{\alpha\beta,\mu\nu} h^{\mu\nu} d^4x,
$$
where the quantity $D^{-1}_{\alpha\beta,\mu\nu}$ in momentum space reads in terms of the gauge fixed coefficients \eqref{donde} as follows
$$
D^{-1}_{\alpha\beta, \mu\nu}=-k^2\bigg[\frac{a}{2} P^2+\frac{a+b}{2} P^1+\frac{a+3d}{2} P^{0-s}
$$
$$
+\frac{a+b+2c+d+2f}{2} P^{0-w}+\frac{\sqrt{3}(c+d)}{2}(P^{0-sw}+P^{0-ws})\bigg]_{\alpha\beta,\mu\nu}.
$$
 The propagator in De Donder gauge is the inverse of the last expression, which is found by the inversion procedure \eqref{inverso} as follows
$$
D_{\alpha\beta, \mu\nu}=-\frac{1}{k^2}\bigg[\frac{2}{a} P^2+\frac{2}{a+b} P^1+\frac{a+b+2c+d+2f}{2D} P^{0-s}
$$
$$
+\frac{a+3d}{2D} P^{0-w}-\frac{\sqrt{3}(c+d)}{2D}(P^{0-sw}+P^{0-ws})\bigg]_{\alpha\beta,\mu\nu}.
$$
Here, the following quantity $$
4D=(a+3d)(a+b+2c+d+2f)-(c+d)^2,$$
has been introduced.

The expressions given above can be simplified further by using \eqref{donde}, which implies that
$a+b=1$,  $c+d=-\frac{1}{2}$  and $b+c+f=0$. These relations allow to express the quantities of interest in terms of two of the functions, which may be  chosen as $a$ and $d$, resulting in
$$
Q_{\alpha\beta, \mu\nu}=-k^2\bigg[\frac{a}{2} P^2+\frac{1}{2} P^1+\frac{a+3d}{2} P^{0-s}
+\frac{2a+d-1}{2} P^{0-w}-\frac{\sqrt{3}}{4}(P^{0-sw}+P^{0-ws})\bigg]_{\alpha\beta,\mu\nu},
$$
\begin{equation}\label{propagador}
D^{\alpha\beta, \mu\nu}=-\frac{1}{k^2}\bigg[\frac{2}{a} P^2+ 2P^1+\frac{2a+d-1}{2D} P^{0-s}
+\frac{a+3d}{2D} P^{0-w}+\frac{\sqrt{3}}{4D}(P^{0-sw}+P^{0-ws})\bigg]_{\alpha\beta,\mu\nu}.
\end{equation}
with
$$
D=\frac{1}{4}(a+3d)(2a+d-1)-\frac{3}{16}.
$$
The quantity \eqref{propagador} is useful for studying the desired process in the eikonal limit.  As a consistency test, it may be noticed that the GR limit, which follows by imposing $F_i(\square)=0$, implies by \eqref{donde} that $a\to 1$ and $2d\to -1$. In this limit, the last expressions reduce to
\begin{equation}\label{relativiza}
Q_{\alpha\beta,\mu\nu}=-\frac{k^2}{2}\eta_{\alpha\mu}\eta_{\beta\nu}+\frac{k^2}{4}\eta_{\alpha\beta}\eta_{\mu\nu},\qquad 
D_{\alpha\beta,\mu\nu}=-\frac{1}{2k^2}\bigg[\eta_{\alpha\mu}\eta_{\beta\nu}+\eta_{\alpha\nu}\eta_{\beta\mu}-\eta_{\alpha\beta}\eta_{\mu\nu}\bigg],
\end{equation}
which are the standard quantities  corresponding to GR in the De Donder gauge. 

\section{The eikonal limit and its topological description}

It is important to remark that there are several  situations in the literature named as eikonal. The one that concerns the present text is given by two highly energetic particles $1$ and $2$ interacting at large impact parameter. The coordinates of these particles are
$$
x_1=(t, x_1, y_1, t)+\delta x_1,\qquad x_2=(t, x_2, y_2,-t)+\delta x_2,
$$
where $\delta x_i$ represents small corrections to the straight line trajectory along the $z$ direction. The deviation angle is assumed to be small and the transverse distances parameterized by $x_1-x_2$  and $y_1-y_2$ are large enough for this to happen.  The energy momentum tensor for such particles in the center of mass frame defined by
$$
p_1=(E,0,0, E)+\delta p_1,\qquad p_2=(E,0,0, -E)+\delta p_2
$$
is given by
$$
T_i^{\mu\nu}=\frac{p_i^\mu p_i^\nu}{E}\delta(x-x_i(t))+\delta T_i^{\mu\nu}
$$
The quantities denoted by $\delta$ are assumed to be small enough. Note that effectively, the interacting particles are being taken as massless and therefore, in this effective description, they are moving approximately at light speed. For this reason, it is convenient to introduce the null coordinates $u=t-z$, $v=t+z$. The flat metric in this coordinates is known to be
$$
g_f=-du dv+dx^2+dy^2.
$$
The non vanishing components of the energy momentum tensor of the particles 1 and 2 in momentum space,  at zeroth order, are simply
\begin{equation}\label{localiza}
T^{uu}_2(k)=4\pi E e^{-ik_x x_1-ik_y y_1}\delta(k_0-k_3),\qquad T^{vv}_1(k)=4\pi E e^{-ik_x x_2-ik_y y_2}\delta(k_0+k_3).
\end{equation}
At this order, the coupling between the particles and the metric perturbation $h_{\mu\nu}$ are given by the interaction lagrangian
$$
L_{int}=T_2^{uu}h_{vv}+T_1^{vv}h_{uu}.
$$
The generic path integral for the interacting model  is then approximated by
$$
Z\sim\int Dh_{\mu\nu} e^{\frac{i}{16\pi G_N}\int [\frac{1}{2}h^{\alpha\beta}D_{\alpha\beta,\gamma\delta}h^{\gamma\delta} +16\pi G_N T_1^{\nu\nu}h_{\mu\mu}+16\pi G_N T_2^{\mu\nu}h_{\nu\nu}] d^4x}
$$
$$
=\int Dh_{\mu\nu} e^{\frac{i}{16\pi G_N}\int [\frac{1}{2}h^{\alpha\beta}D_{\alpha\beta,\gamma\delta}h^{\gamma\delta}+16\pi G_N T_2^{uu}h_{vv}+16\pi G_N T_1^{vv}h_{uu}] d^4x}.
$$
The resulting model is quadratic in the metric perturbation, and only the components $h_{uu}$ and $h_{vv}$ are coupled to the energy momentum tensor.  As the particle movement is directed almost entirely along the $z$ direction, the perturbations in the transversal directions $x$, $y$ can be neglected or are sub-leading. In this effective description, one  may asssume that  $h_{xi}=h_{yi}=0$ for every $i$ coordinate. Also, $h_{uv}$ is not coupled to the energy momentum tensor. These components are defined by the boundary conditions at the path integral, and can be chosen to vanish. Therefore the path integral involves the integration on two metric components
$$
Z\sim\int Dh_{uu} Dh_{vv} e^{\frac{i}{16\pi G_N }\int [h^{uu}D_{vv,uu}h^{vv}+\frac{1}{2}h^{uu}D_{vv,vv}h^{uu}+\frac{1}{2}h^{vv}D_{uu,uu}h^{vv}+16\pi G_N T_2^{uu}h_{vv}+16\pi G_N T_1^{vv}h_{uu}] d^4x}.
$$
The components $D_{uu,vv}$, $D_{uu,uu}$ and $D_{vv,vv}$ of the propagator can be found from \eqref{ripol}. They are very simple since the deltas $\delta(k_0-k_3)$ and $\delta(k_0+k_3)$ fix $k_0=k_3=0$.  This implies that $\square$ reduces to $\Delta$ with $\Delta$ the laplacian corresponding to the transverse directions defined by the coordinates $x$ and $y$. The calculation of the propagator is simpler in momentum space, since it is easier to impose  $k_0=k_3=0$. The result is 
\begin{equation}\label{smatrix}
Z=\int Dh_{uu} Dh_{vv} 
e^{\frac{i}{16\pi G_N }\int  [h_{uu}\Delta a(\Delta) h_{vv}+h_{vv}\Delta a(\Delta) h_{uu}+16\pi G_N T_2^{uu}h_{vv}+16\pi G_N T_1^{vv}h_{uu}]d^4x}.
\end{equation}
This theory is quadratic and topological, since it contains no time derivatives. Therefore, the fields are constrained by the classical equations of motion
$$
\Delta a(\Delta) h_{vv}+16\pi G_N T_2^{uu}=0,\qquad \Delta a(\Delta) h_{uu}+16\pi G_N T_1^{vv}=0.
$$
Defining the Green function of the operator $\Delta a(\Delta)$ by $G(x,y)$
\begin{equation}\label{green}
\Delta a(\Delta) G(x, y, r, s)=16\pi G_N\delta(x-r)\delta(y-s),
\end{equation}
 it follows that
\begin{equation}\label{smatrix2}
 Z\sim\exp\{i\int  T_1^{uu}(t, r_1, s_1, z)G(r_1,s_1, r_2, s_2)T_2^{vv}(t,r_2, s_2,z)\;dz\, dt\,d r_1 \,ds_1\, dr_2\,ds_2\}.
\end{equation}
It may be surprising that this formula depends only on $a(\Delta)$, and is independent on the other coefficients \eqref{donde} defining the lagrangian. The next section will give an explanation.
Before studying the consequences of the above formula for $Z$, it is of interest to derive the topological effective theory leading to this model \cite{verlinde}. In the de Donder gauge employed here it is clear that $h=\eta^{uu}h_{uu}+\eta^{vv}h_{vv}=0$, therefore the gauge condition is reduced to
$$
\partial_{v}h_{uu}=\partial_{u}h_{vv}=0.
$$
Therefore, a coordinate dependence is erased on these components. One may introduce quantities $X^u$ and $X^v$ such that
$$
h_{uu}=\partial_{u} X^{u}(u, x, y),\qquad h_{vv}=\partial_{v} X^{v}(v, x, y).
$$
In addition, as in coordinate space the components $T^{uu}$ and $T^{vv}$ for the particles under consideration, are $v$ and $u$ independent respectively, they can be written as
$$
T^{uu}=\partial_v P^v(v, x,y),\qquad T^{vv}=-\partial_u P^u(u, x,y).
$$
Taking into account this dependence, the action may be expressed as follows
$$
S=\int[\partial_v X^v\Delta a(\Delta)\partial_u X^u+\partial_u X^u\Delta a(\Delta)\partial_v X^v
+\partial_v X^v\partial_u P^u-\partial_u X^u\partial_v P^v]d^4x
$$
$$
=\int[\partial_v( X^v\Delta a(\Delta)\partial_u X^u+ X^v\partial_u P^u)+\partial_u (X^u\Delta a(\Delta)\partial_v X^v
- X^u\partial_v P^v)]d^4x.
$$
This can be written as a boundary theory
$$
S=\oint_C d\tau \int[ X^v\Delta a(\Delta)\partial_u \dot{X}^u+ X^v\partial_u \dot{P}^u-X^u\Delta a(\Delta)\partial_v \dot{X}^v
- X^u\partial_v \dot{P}^v] dx dy,
$$
where $C$ is a boundary surface $(t(\tau), x(\tau))$ and the dot is differentiation. 

The reader may realize that after gauge fixing, there should appear Faddeev-Popov ghosts, and the change from the variables $h_{ij}$ to $X^i$ may induce a Jacobian inside the path integral. The effect of these cancels for GR \cite{verlinde} and, as far the authors understand, this cancellation generalizes to the present context, since it is not particularly dependent on the gravity model. 

\section{A deeper look to the shock wave interpretation}

It is known that in GR the above results may be interpreted in terms of shock waves  The natural question is if this is true for the general models \eqref{tat}.  This requires the analysis of the classical equations of motion, which can be found in \cite{koshelev1}-\cite{koshelev3}. For simplicity, it will be setted up $F_3(\square)=0$. Up to certain conventions, these are expressed as
\cite{koshelev1} 
$$
[1+2F_1(\square) R]G_\mu^\nu=16\pi G_N T^\nu_\mu-\frac{1}{2}RF_1(\square)R\delta_\mu^\nu+(2\nabla_\mu \nabla^\nu-\delta^\nu_\mu \square)F_1(\square)R-2R^\nu_\beta F_2(\square) R^\beta_\mu
$$
$$
-\frac{1}{2}\delta^\nu_\mu R^\alpha_\beta F_2(\square) R^\beta_\alpha-2(\nabla_\rho\nabla_\mu F_2(\square)R^{\nu\rho}+\frac{1}{2}\square F_2(\square)R^\nu_\mu+\frac{1}{2}\delta^\nu_\mu \nabla_\rho\nabla_\alpha F_2(\square)R^{\rho\alpha})
$$
$$
+\sum_{n=1}^\infty f_{1n}\sum_{l=0}^{n-1}\partial_\mu \square^l R \partial^\nu \square^{n-l-1} R-\frac{1}{2}\delta_\mu^\nu\sum_{n=1}^\infty f_{1n}\sum_{l=0}^{n-1}\partial_\alpha\square^l R \partial^\alpha \square^{n-l-1} R
$$
$$
-\frac{1}{2}\delta_\mu^\nu\sum_{n=1}^\infty f_{1n}\sum_{l=0}^{n-1} \square^l R \square^{n-l} R-\sum_{n=1}^\infty f_{2n}\sum_{l=0}^{n-1}  \nabla_\mu\square^l R^\alpha_\beta \nabla^\nu \square^{n-l-1} R^\beta_\alpha
$$
$$
+\frac{1}{2}\delta_\mu^\nu\sum_{n=1}^\infty f_{2n}\sum_{l=0}^{n-1} \nabla_\gamma\square^l  R^\alpha_\beta \nabla^\gamma \square^{n-l-1} R^\beta_\alpha+\frac{1}{2}\delta_\mu^\nu\sum_{n=1}^\infty f_{2n}\sum_{l=0}^{n-1} \square^l  R^\alpha_\beta  \square^{n-l} R^\beta_\alpha
$$
\begin{equation}\label{koshe}
-2\sum_{n=1}^\infty f_{2n}\sum_{l=0}^{n-1} \nabla_\beta[(\square^l  R^\beta_\gamma )\nabla^\mu \square^{n-l-1} R^\gamma_\nu-\nabla^\mu(\square^l  R^\beta_\gamma)\square^{n-l-1} R^\gamma_\nu].
\end{equation}
This is the formula of that reference, up to a redefinition of the $F_i(\square)$ up to constants, conventions about the Ricci tensor definitions, and so on. Despite the complexity of this system of equations, for a  geometry of the form
\begin{equation}\label{shock}
g=-du dv+H(u,x,y)du^2+dx^2+dy^2,
\end{equation}
the last equations of motion simplify considerably, as it will be shown now. Note that this metric ansatz, in particular, includes shock-wave geometries. First, the inverse metric is calculated as
\begin{equation}\label{shock2}
g^{-1}=-4\frac{\partial}{\partial u}\otimes \frac{\partial}{\partial v}-4H(u,x,y)\frac{\partial}{\partial v}\otimes \frac{\partial}{\partial v}+\frac{\partial}{\partial x}\otimes \frac{\partial}{\partial x}+\frac{\partial}{\partial y}\otimes \frac{\partial}{\partial y},
\end{equation}
and in particular $g^{uu}=0$. The non vanishing Christoffel symbols are \cite{shock1}
$$
\Gamma_{uu}^{v}=-\partial_u H,\qquad \Gamma_{xu}^{v}=-\partial_x H,\qquad \Gamma_{yu}^{v}=-\partial_y H,
$$
\begin{equation}\label{cristo}
\Gamma_{uu}^{x}=-\frac{1}{2}\partial_x H,\qquad \Gamma_{uu}^{y}=-\frac{1}{2}\partial_y H.
\end{equation}
In these terms \cite{campanelli}-\cite{shock1} the only non zero components of the curvature and Ricci tensor are
\begin{equation}\label{curva}
R_{iuju}=-\frac{1}{2}\partial_i \partial_j H,\qquad R_{uu}=-\frac{1}{2}\Delta H,
\end{equation}
where $i, j$ run through the transversal coordinates $x, y$ and $\Delta$ is the transversal Laplacian.
Clearly
$$
R=g^{\alpha\beta} R_{\alpha\beta}=g^{uu}R_{uu}=0,
$$
since $g^{uu}=0$. This simplifies notably the equations of motion, as it throws all the terms proportional to the scalar curvature.  In addition,  this last property of the metric implies, for instance, that
\begin{equation}\label{preti}
R_{\alpha\beta}R^{\alpha\beta}=R_{uu} R_{\alpha\beta}g^{\alpha u} g^{\beta u}=0,
\end{equation}
since there only a component with upper index $u$ namely,  $g^{uv}=-4$, in \eqref{shock2} and $R_{\alpha\beta}$ has only  non zero $R_{uu}$ component. Also $R_{\alpha\beta\gamma\delta}R^{\alpha\beta\gamma\delta}=0$. 

Note that, although the Ricci tensor has only one component, its covariant derivatives may give several components. To see how many of them, there are some useful formulas that can be derived that simplify further the equations of motion. First, assuming that $a\neq u$, deduce that
\begin{equation}\label{prima}
\nabla_\beta R_{ua}=\partial_\beta R_{ua}+\Gamma_{\beta u}^\alpha R_{\alpha a}+\Gamma_{\beta a}^\alpha R_{\alpha u}=\Gamma_{\beta a}^u R_{u u}=0,
\end{equation}
the first two terms vanish due to the fact that $R_{ua}=0$ if $a\neq u$, and the last 
due to the above found Christoffel symbols, which contain no component $\Gamma^{u}_{ab}$ with upper index $u$. Now, with this formula, valid for $a\neq u$, and the following action
$$
\nabla_\alpha\nabla_\beta R_{ua}=\partial_\alpha\nabla_\beta R_{ua}+\Gamma_{\alpha\beta}^\gamma \nabla_\gamma R_{ua}+\Gamma_{\alpha u}^\gamma \nabla_\beta R_{\gamma a}+\Gamma_{\alpha a}^\gamma \nabla_\beta R_{u\gamma},
$$
it follows, since $R_{ua}=0$ that
\begin{equation}\label{segunda}
\nabla_\alpha\nabla_\beta R_{ua}=\Gamma_{\alpha a}^\gamma \nabla_\beta R_{u\gamma}=\Gamma_{\alpha a}^u \nabla_\beta R_{u u}=0,
\end{equation}
since there is no Christofell in \eqref{cristo} which has $u$ as upper index.  In addition, for $a, b\neq u$, it is seen that 
\begin{equation}\label{tercera}
\nabla_\beta R_{ba}=\partial_\beta R_{ba}+\Gamma_{\beta b}^\alpha R_{\alpha a}+\Gamma_{\beta a}^\alpha R_{\alpha b}=0,
\end{equation}
as $R_{ab}=0$ for this choice of indices.  The same reason implies that
$$
\nabla_\alpha\nabla_\beta R_{ba}=\partial_\alpha\nabla_\beta R_{ba}+\Gamma_{\alpha\beta}^\gamma \nabla_\gamma R_{ba}+\Gamma_{\alpha b}^\gamma \nabla_\beta R_{\gamma a}+\Gamma_{\alpha a}^\gamma \nabla_\beta R_{b\gamma}=0,
$$
 Therefore the only non vanishing contribution of the covariant derivatives will be due to the component $R_{uu}$. They are
\begin{equation}\label{cuarta}
\nabla_\beta R_{uu}=\partial_\beta R_{uu},\qquad \nabla_\alpha\nabla_\beta R_{uu}=\partial_\alpha\partial_\beta R_{uu}+\Gamma^\gamma_{\alpha\beta} \partial_\gamma R_{uu}.
\end{equation}
By multiplying the second with $g^{\alpha\beta}$ it is found that 
\begin{equation}\label{quinta}
\square R_{uu}=-\frac{1}{2}\Delta^2 H,\qquad \square R_{au}=\square R_{ab}=0.
\end{equation}
To see this, note that \eqref{shock2} and \eqref{cristo} imply that $g^{\alpha\beta} \Gamma_{\alpha\beta}^\gamma=0$. The last equation then follows directly from \eqref{shock2} and the expression in \eqref{curva} for $R_{uu}$.

In addition, the repetition of the above arguments \eqref{prima}-\eqref{quinta} show that $\square^n R_{ua}=0$. The same arguments applied to $\square R_{\alpha\beta}$ leave the following recursion for the wave operator action
\begin{equation}\label{recu1}
\square^{n+1}R_{uu}=\Delta \square^n R_{uu}=-\frac{1}{2}\Delta^{n+2}H,\qquad \square^n R_{au}=\square^n R_{ab}=0.
\end{equation}
This equation implies, in a very schematic form, that $\square R_{\alpha\beta}\sim R_{\alpha\beta}$.
Also
\begin{equation}\label{recu2}
\nabla^\eta R_{\eta u}=g^{\eta \alpha}\nabla_\alpha R_{\eta u}=g^{u \alpha}\nabla_\alpha R_{u u}=-2\nabla_v R_{uu}=\partial_v R_{uu}+2\Gamma^\alpha_{vu}R_{\alpha u}=0,
\end{equation}
due to the Christofell symbols \eqref{cristo} and the fact that $R_{uu}$ depends on $H(x,y, u)$, which is $v$ independent. The same reasoning shows that
\begin{equation}\label{recu3}
\nabla^\eta \square^n R_{\eta u}=0.
\end{equation}
In these terms the whole equation \eqref{koshe} for $G_{uu}$ can be worked out as follows. Since $R=0$, these equations are
$$
G_{uu}=16\pi G_N T_{uu}-2R_{\beta u} F_2(\square) R^\beta_u-\frac{1}{2} g_{uu}R^\alpha_\beta F_2(\square) R^\beta_\alpha
-2(\nabla_\rho\nabla_u F_2(\square)R_u^{\rho}
$$
$$
+\frac{1}{2}\square F_2(\square)R_{uu}+\frac{1}{2}g_{uu}\nabla_\rho\nabla_\alpha F_2(\square)R^{\rho\alpha})-\sum_{n=1}^\infty f_{2n}\sum_{l=0}^{n-1}  \nabla_u\square^l R^\alpha_\beta \nabla_u \square^{n-l-1} R^\beta_\alpha
$$
$$
+\frac{1}{2} g_{uu}\sum_{n=1}^\infty f_{2n}\sum_{l=0}^{n-1} \nabla_\gamma\square^l  R^\alpha_\beta \nabla^\gamma \square^{n-l-1} R^\beta_\alpha+\frac{1}{2}g_{uu}\sum_{n=1}^\infty f_{2n}\sum_{l=0}^{n-1} \square^l  R^\alpha_\beta  \square^{n-l} R^\beta_\alpha
$$
\begin{equation}\label{kosher}
-2\sum_{n=1}^\infty f_{2n}\sum_{l=0}^{n-1} \nabla_\beta[(\square^l  R^{\beta\gamma} )\nabla_u \square^{n-l-1} R_{\gamma u}-\nabla_u(\square^l  R^{\beta\gamma})\square^{n-l-1} R_{\gamma u}].
\end{equation}
A large amount of terms of the last expression are gone. To see this, note that the second term of the right side of \eqref{kosher}
$$
-2R_{\beta u} F_2(\square) R^\beta_u=0.
$$
The reason is that \eqref{recu1} shows that $\square R_{\alpha\beta}\sim R_{\alpha \beta}$ and a reasoning similar to \eqref{preti} works, as this reasoning involves only the indices. The same argument leads to the vanishing of the third term in this geometry
$$
-\frac{1}{2} g_{uu}R^\alpha_\beta F_2(\square) R^\beta_\alpha=0,
$$
The fourth term and sixth term vanish
$$
\nabla_\rho\nabla_u F_2(\square)R_u^{\rho}=0,\qquad \frac{1}{2}g_{uu}\nabla_\rho\nabla_\alpha F_2(\square)R^{\rho\alpha}=0,
$$
due to the relation \eqref{recu3}. Consider now the seventh term. Its vanishing
$$
\sum_{n=1}^\infty f_{2n}\sum_{l=0}^{n-1}  \nabla_u\square^l R^\alpha_\beta \nabla_u \square^{n-l-1} R^\beta_\alpha=0
$$
can be seen from the fact that $\square R_{\alpha\beta}\sim R_{\alpha \beta}$, thus the formulas analogous to \eqref{tercera} and \eqref{cuarta}
and \eqref{preti} can be applied to lead to the result. The same applies to the eight term of the equation \eqref{kosher}.
The last one is
\begin{equation}\label{vanisho}
-2\sum_{n=1}^\infty f_{2n}\sum_{l=0}^{n-1} \nabla_\beta[(\square^l  R^{\beta\gamma} )\nabla_u \square^{n-l-1} R_{\gamma u}-\nabla_u(\square^l  R^{\beta\gamma})\square^{n-l-1} R_{\gamma u}].
\end{equation}
To see the vanishing of the term note that
\begin{equation}\label{preti2}
R_{\alpha\beta}R^{\alpha\gamma}=R_{uu} R_{\alpha\beta}g^{\alpha u}g^{\beta \gamma}=0,
\end{equation}
since there only a component with upper index $u$ namely,  $g^{uv}=-4$, in \eqref{shock2} and $R_{\alpha\beta}$ has only  non zero $R_{uu}$ component. The action $\square^n R_{\alpha\beta}\sim R_{\alpha\beta}$ and formulas such as \eqref{tercera} and \eqref{cuarta} adapted to the case where the $\square^n$ operator is acting, leads to $\nabla_\mu \nabla^n R_{\alpha\beta}=\partial_\mu \nabla^n R_{\alpha\beta}$. So, the reasoning analogous to \eqref{preti2} leads to the vanishing of \eqref{vanisho}. Therefore, only the fifth term in \eqref{kosher} survives, and the equation becomes
$$
G_{uu}-\frac{1}{2}\square F_2(\square)R_{uu}=16\pi G_N T_{uu},
$$
or in terms of $H$ it follows that
$$
\Delta H-\frac{1}{2}\square F_2(\square)\Delta H=-32G_NT_{uu},
$$
Note that \eqref{recu1} and \eqref{recu2} imply that the derivatives of the Ricci tensor in the wave operator involve only the transversal coordinates. Therefore
\begin{equation}\label{motion}
\Delta H-\frac{1}{2}\Delta F_2(\Delta)\Delta H=-32G_NT_{uu}.
\end{equation}
Since it was chosen $F_3(\square)$ then the definition \eqref{donde} lead to
\begin{equation}\label{motiono}
\Delta  a(\Delta) H=-32G_NT_{uu}.
\end{equation}
The left hand is the operator in \eqref{green}.  For a shockwave geometry in flat space
$$
H=f(x,y)\delta(u).
$$
it follows that  the last equation, for a particle energy momentum tensor, becomes
\begin{equation}\label{green2}
\Delta a(\Delta) f(x, y)=16\pi G_N\delta(x-r)\delta(y-s),
\end{equation}
which is exactly the one defining the Green  function \eqref{green}.  Therefore the profiles $h_{uu}$ and $h_{vv}$ correspond in the eikonal limit to shock wave profiles. This explains why only $a(\Delta)$ is involved, since the curvature term proportional to $F_1(\square)$ does not contribute, as the curvature $R=0$ for shock-waves.

The result is intuitive for the author. The high energy particles move almost at speed of light in the eikonal limit and somehow, a shock front has to be involved in this limit. 

\section{The eikonal S-matrix}

In the semi classical limit considered here, one may invoke the definition of the S-matrix in quantum mechanics as mean values of the operator
$$
\hat{S}=e^{-i\int_{-\infty}^\infty H_i(t)dt},
$$
with $H_I(t)$ the interaction hamiltonian. In the present case this interaction hamiltonian will be
$$
H_{int}=T_2^{uu}h_{vv}+T_1^{vv}h_{uu},
$$
and it is clear from \eqref{smatrix} that $Z$ is precisely the mean value of the exponential of this operator.  Therefore at the approximation taken, in which the theory is quadratic in the fields, one may assume that
$$
\hat{S}=Z=\exp\{i\int  T_1^{uu}(t, r_1, s_1, z)G(r_1,s_1, r_2, s_2)T_2^{vv}(t,r_2, s_2,z)\;dz\, dt\,d r_1 \,ds_1\, dr_2\,ds_2\},
$$
where \eqref{smatrix2} was taken into account as well. As the energy momentum tensors \eqref{localiza} are localized by Dirac delta functions, it follows that
$$
\hat{S}=Z=\exp\{i E^2 G(x_1,y_1, x_2, y_2)\},
$$
Since $G$ is, for a flat space transversal background, dependent only on $x_2-x_1$ and $y_2-y_1$, it is convenient to write everything in covariant form in terms of the linear and angular momentum
$$
P=p_{1\mu}+p_{2\mu},\qquad J_\mu=\frac{1}{|P|}\epsilon_{\mu\nu\alpha\beta}p_1^\nu p_2^\alpha (u_2-u_1)^\beta,
$$
where $u_i$ are generic position coordinates for the particle. This leads, in the massless limit, to the expressions
$$
2p_1^\mu p_{2\mu}=P^2,\qquad |x_2-x_1|^2+|y_2-y_1|^2=\frac{J^2}{P^2}.
$$
The Green function can be expressed as
$$
G(x_1, x_2, y_1, y_2)=G(x_1-x_2, y_1- y_2)=F\bigg(\frac{J^2}{P^2}\bigg).
$$
In the angular momentum basis $|P, l, m>$ the S-matrix is
$$
\hat{S}|P, l, m>=e^{2i\delta_l(P) }|P, l, m>,\qquad \delta_l(P)=\frac{P^2}{2}F\bigg(\frac{l(l+1)}{P^2}\bigg).
$$
For Stelle gravity, for instance, which corresponds to $F_1(\square)=a$ and $F_2(\square)=b$ and $F_3(\square)=c$, the Green function is given by the following equation
$$
\Delta (1-\beta \Delta)G(x-r,y-s)=16\pi G_N \delta(x-r)\delta(y-s),
$$
which is solved as 
$$
\delta_l(P)=-8 G_NP^2[\log(\mu \rho)+K_0(\frac{1}{\sqrt{\beta}} \rho)],
$$
where
$$
\beta=\frac{a-c}{2\kappa},
$$
$\mu$ is a quantity that makes the logarithm argument dimensionless, and $\rho$ is the transversal distance between the particles 1 and 2. In other words
$$
\rho^2=\frac{J^2}{P^2}.
$$
The differential cross section is
$$
\frac{d\sigma}{d\theta}=|f(\theta)|^2,\qquad f(\theta)=\frac{1}{2i|P|}\sum_{l=0}^\infty (2l+1)(e^{2i\delta_l(P)}-1)P_l(\cos\theta).
$$
Taking into account that $P_l(\cos\theta)\to J_0((2l+1)\sin\frac{\theta}{2})$ for small $\theta$ and large $l$, then by defining the impact parameter $b=\sqrt{\frac{l(l+1)}{|P|}}$ and passing the sum of $l$ to an integral in $b$, the result can be found for different gravity models.  In order to give an example consider Stelle gravity, for which the phase is given by
$$
\delta_l(P)=-8 G_NP^2[\frac{1}{2}\log\bigg(\frac{\mu^2 l(l+1)}{P^2}\bigg)+K_0\bigg(\sqrt{\frac{ l(l+1)}{\beta P^2}}\bigg)],
$$
$\mu^2$ is a quantity that renders the logarithm argument dimensionless. The limiting cases for the Bessel function
$K_0(x)$ present in the last expression are the following.  For $l(l+1)<<-\beta P^2$ it is approximated by
$$
K_0\bigg(\sqrt{\frac{l(l+1)}{\beta P^2}}\bigg)\sim-\bigg[\frac{1}{2}\log\bigg(\frac{l(l+1)}{ 4\beta P^2}\bigg)+\gamma\bigg]\bigg(1+\frac{l(l+1)}{ 4\beta P^2}\bigg)+\frac{l(l+1)}{ 4\beta P^2}.
$$
Here $\gamma$ is the Euler-Mascheroni constant. Instead for $l(l+1)>>-\beta P^2$, it decays exponentially
$$
K_0\bigg(\sqrt{\frac{l(l+1)}{ \beta P^2}}\bigg)\sim-\sqrt{\frac{\pi\beta P^2}{2l(l+1)}}\exp\bigg(\sqrt{\frac{l(l+1)}{\beta P^2}}\bigg).
$$
This shows that the phase for $l(l+1)<<-\beta P^2$ is
$$
\delta_l(P)=-8G_N P^2\bigg[\frac{1}{2}\log(\beta\mu^2)-\gamma -\bigg(\frac{1}{2}\log\bigg(\frac{l(l+1)}{ 4\beta P^2}\bigg)+\gamma-1\bigg)\frac{l(l+1)}{ 4\beta P^2}\bigg].
$$
For $l(l+1)>>-\beta P^2$ the decaying exponential may be omitted as a first approximation, leading to
$$
\delta_l(P)=4 G_NP^2\log\bigg(\frac{\mu^2 l(l+1)}{P^2}\bigg).
$$
Then the sum may be replaced by an integral by taking into account that $P_l(\cos\theta)\to J_0((2l+1)\sin\frac{\theta}{2})$. The result is as follows
$$
f(\theta)\sim -i|P|\int_0^\infty  be^{2i\delta_l(P)}J_0(2b|P|\sin\frac{\theta}{2}) db-\frac{1}{2i|P|}\sum_{l=0}^\infty (2l+1)P_l(\cos\theta).
$$
There is no need to make the replacement of the sum by an integral in the phase independent term, as the sum can be evaluated by using properties of Legendre polynomials such as
$$
\sum_{n=0}^\infty P_n(x)t^n=\frac{1}{\sqrt{1-2xt+t^2}},\qquad \sum_{n=1}^\infty n P_n(x)t^{n-1}=\frac{x-t}{\sqrt{(1-2xt+t^2)^3}}.
$$
In these terms, the following estimation is found
$$
f(\theta)\sim -i|P|\int_0^{\sqrt{\beta}}  be^{2i\delta_l(P)} J_0(2b|P|\sin\frac{\theta}{2}) db-i|P|\int_{\sqrt{\beta}}^\infty  b e^{2i\delta_l(P)}J_0(2b|P|\sin\frac{\theta}{2}) db
$$
\begin{equation}\label{relax}
+\lim_{t\to 1}\frac{1}{2i|P|}\frac{1}{\sqrt{1+t^2-2t\cos\theta}}+\lim_{t\to 1}\frac{1}{2i|P|}\frac{2\cos\theta-2t}{\sqrt{(1+t^2-2t\cos\theta)^3}}.
\end{equation}
The last two terms cancel in the limit $t\to 1$. For the remaining integrals, it is useful to employ the formulas
\begin{equation}\label{zauber}
\int_0^1 x^\mu J_\nu(ax)dx=\frac{2^\mu}{a^\mu}\frac{\Gamma(\frac{\nu+\mu+1}{2})}{\Gamma(\frac{\nu-\mu+1}{2})}+\frac{1}{a^\mu}[(\mu+\nu-1)J_{\nu}(a) S_{\mu-1,\nu-1}(a)-J_{\nu-1}(a) S_{\mu,\nu}(a)],
\end{equation}
\begin{equation}\label{zauber2}
\int_0^\infty x^\mu J_\nu(ax)dx=\frac{2^\mu}{a^\mu}\frac{\Gamma(\frac{\nu+\mu+1}{2})}{\Gamma(\frac{\nu-\mu+1}{2})},
\end{equation}
where $S_{\mu,\nu}(x)$ are the Lommel functions, defined in series by the formula
$$
S_{\mu,\nu}(x)=x^{\mu-1}\sum_{m=0}^\infty (-1)^m\frac{\Gamma\bigg(\frac{\mu+\nu+1}{2}\bigg)\Gamma\bigg(\frac{\mu-\nu+1}{2}\bigg)}{\Gamma\bigg(\frac{\mu-\nu+3+2m}{2}\bigg)\Gamma\bigg(\frac{\mu+\nu+3+2m}{2}\bigg)}\frac{x^m}{2^m},
$$
\begin{equation}\label{lommel}
+2^{\mu-1}\Gamma\bigg(\frac{\mu-\nu+1}{2}\bigg)\Gamma\bigg(\frac{\mu+\nu+1}{2}\bigg)
[\sin \frac{\pi(\mu-\nu)}{2}J_\nu(x)-\cos \frac{\pi(\mu-\nu)}{2}Y_\nu(x)].
\end{equation}
It is important to remark the following. The  first integral formula is valid for 
$$
\Re(\mu+\nu)>-1,\qquad a>0,
$$
while the second is valid for 
$$
-\Re(\nu)-1<\Re(\mu)<\frac{1}{2},\qquad a>0.
$$
This second condition will be violated and the integral of the type \eqref{zauber2} to be found below  is in fact divergent. However, the right hand side of  \eqref{zauber2} is convergent, under certain assumptions. This convergent expression, extended to the forbidden parameter region, is the regularized version of the otherwise divergent integral. This will be the regularization to be employed here.

The above considerations lead to the estimation for Stelle gravity
$$
f(\theta)\sim \frac{i\beta^{\frac{1}{2}-8iG_N P^2} \mu^{-16iG_N P^2}e^{16i G_N P^2\gamma}}{2\sin\frac{\theta}{2}}J_{-1}(2\sqrt{\beta}|P|\sin\frac{\theta}{2}) S_{0,1}(2\sqrt{\beta}|P|\sin\frac{\theta}{2})
$$
$$
-\frac{i |P|\mu^{-16iG_N P^2}}{(|P|\sin\frac{\theta}{2})^{1-8iG_NP^2}}\frac{\Gamma(1-4iG_NP^2)}{\Gamma(-4iG_NP^2)}+\frac{i\sqrt{\beta}|P|(\mu^2)^{8iG_N P^2}}{(|P|\sin\frac{\theta}{2})^{1-8iG_NP^2}}\frac{\Gamma(1-4iG_NP^2)}{\Gamma(-4iG_NP^2)}
$$
$$
-\frac{i|P|\sqrt{\beta}\mu^{-16iG_N P^2}}{(2|P|\sin\frac{\theta}{2})^{1-8iG_NP^2}}[-8iG_NP^2J_{0}(2\sqrt{\beta}|P|\sin\frac{\theta}{2}) S_{-8iG_NP^2,-1}(2\sqrt{\beta}|P|\sin\frac{\theta}{2})
$$
$$
-J_{-1}(2\sqrt{\beta}|P|\sin\frac{\theta}{2}) S_{1-8iG_NP^2,0}(2\sqrt{\beta}|P|\sin\frac{\theta}{2})].
$$
It is interesting to check  that the limit of GR, which corresponds to $\beta\to 0$, gives a well defined result. The definition \eqref{lommel}, together with the fact that $Y_n(x)\sim J_n(x)\log(x)$,  shows that only the second term of $f(\theta)$ survives when $\beta\to 0$, that is
$$
f(\theta)\sim-\frac{i |P|\mu^{-16iG_N P^2}}{(|P|\sin\frac{\theta}{2})^{1-8iG_NP^2}}\frac{\Gamma(1-4iG_NP^2)}{\Gamma(-4iG_NP^2)}
$$
This is the result corresponding to GR.

It may be interesting to analyze further the derivation given in \cite{verlinde} by interpreting the result in terms of the curvatures of the transversal  and longitudinal components. In addition, it may be a relevant task to generalize the results to curved transversal spaces, where results analogous to \cite{torlacius}-\cite{torlacius2} may be derived. Finally, the study of modular fluctuations of the above found shock wave geometries \cite{verlinde2}, for which the topological version found in the present paper may be an interesting lead. We leave these issues for a future investigation.

\section*{Acknowledgements}
The author is supported by CONICET, Argentina and the Grant
PICT 2020-02181. The author acknowledge the  BLTP Laboratory of JINR for their hospitality during the completion of this work.

\end{document}